# Second-order Vernier dual-comb ranging with a kilometer-scale non-ambiguity range at a 32 MHz refresh rate

Yuan Chen[1†], Jia Xu[1†], Zhuoren Wan[1,2], Jieming Zhang[1], Mei Yang[1], Wending Huang[1], Rui Zhu[1], Zhen Hu[1], Xiangze Ma[1], Xiuxiu Zhang[1], Cong Jiang[1], Zhaoyang Wen[1,2], Zijian Wang[1,2*], Ming Yan[1,2,4*], Min Li[3*], and Heping Zeng[1,2,5]

[1]State Key Laboratory of Precision Spectroscopy, and Hainan Institute, East China Normal University, Shanghai 200062, China

[2]Chongqing Key Laboratory of Precision Optics, Chongqing Institute of East China Normal University, Chongqing 401120, China

[3]School of Optical-Electrical and Computer Engineering, University of Shanghai for Science and Technology, Shanghai 200093, China

[4]Collaborative Innovation Center of Extreme Optics, Shanxi University, Taiyuan, Shanxi 030006, People's Republic of China

[5]Jinan Institute of Quantum Technology, Jinan, Shandong 250101, China

† These authors contribute equally.

E-mail: zjwang@lps.ecnu.edu.cn; myan@lps.ecnu.edu.cn; minli1220@usst.edu.cn

**Abstract:** Dual-comb ranging is a powerful technique for absolute distance measurement. However, conventional approaches face an inherent trade-off between measurement refresh rate and non-ambiguity range (NAR). Here, we introduce second-order Vernier dual-comb ranging, which decouples the NAR from the refresh rate. Three repetition-frequency states are generated sequentially using a single intensity modulator. Combining them through a fixed optical delay forms two dual-comb pairs with interchanged ranging and sampling roles. The pairwise repetition-frequency differences near 32 MHz set the refresh rate, whereas their second-order difference of 137 kHz sets an ideal NAR of 2.19 km in group optical path, a 233-fold extension over first-order Vernier ranging at the same repetition-frequency difference. Absolute ranging is demonstrated with fiber lengths up to 1358.6 m. Reference-assisted timing correction yields an Allan deviation of approximately 1.14 μm at an effective averaging time of 0.512 ms for the longest fiber. In dynamic tests, the pulse orders are recovered independently in each measurement cycle as a moving delay line carries the target across a pulse-order boundary, and a 19.2 mm path switch every 0.5 μs is resolved between adjacent interferograms at the 32 MHz refresh rate. By encoding multiple comb states in a programmable temporal sequence, this architecture extends ambiguity resolution beyond the repetition-frequency interchanging dual-comb limit while sharing a single comb-generation channel.

## 1. Introduction

Light detection and ranging (LiDAR) is essential for a wide range of applications, including large-scale mapping [1,2], autonomous navigation [3-5], and aerospace positioning [6,7]. These applications often involve targets at unknown distances and with rapidly changing positions. Reliable measurements therefore require both a large non-ambiguity range (NAR) for absolute distance determination and a high refresh rate for tracking rapid motion.

As an advanced light source, an optical frequency comb features a broad spectrum of equally spaced, mutually coherent frequency lines [8-10]. These properties make it a powerful tool for optical metrology [11-15]. Notably, dual-comb ranging enables rapid distance measurements without mechanical scanning through multiheterodyne detection of two combs with slightly different repetition frequencies [16-22]. However, the periodic pulse train limits the NAR to the distance corresponding to one pulse period. Exchanging the roles of the ranging and sampling combs extends the NAR through the Vernier effect, but this comes at the expense of measurement speed [16,18,23-25].

To overcome this trade-off, other dual-comb ranging methods have been explored. Pairing a chaotic signal comb with a soliton local-oscillator comb removes range ambiguity, but it requires multiple wavelength demultiplexers, many balanced photodetectors, and heavy real-time cross-correlation [26]. To simplify the setup, frequency-swept dual-comb ranging linearly sweeps the optical frequency, yet it suffers from sweep nonlinearity and distortion, limiting the single-channel sweep rate to hundreds of kilohertz [27]. Therefore, achieving both a large NAR and a high refresh rate in a simple system remains a challenge.

Here, we introduce second-order Vernier dual-comb ranging using a single intensity modulator to extend the NAR while maintaining a high refresh rate. The modulator sequentially generates three repetition-frequency states, which are combined through a fixed optical delay to form two comb pairs. Each comb pair forms a first-order Vernier scale given by its repetition-frequency difference near 32 MHz. Because the two repetition-frequency differences differ slightly, the two first-order scales in turn form a Vernier with each other. This second-order

Vernier, given by their 137 kHz difference, determines the extended NAR, while the first-order differences give the refresh rate. This configuration provides an ideal NAR of 2.19 km in group optical path, 233 times that of conventional Vernier ranging at the same refresh rate. Experimentally, we demonstrate absolute distance measurements over 1358.6 m of fiber, corresponding to a group optical path of approximately 1.99 km. Dynamic measurements further demonstrate that the method can determine absolute distances when the target moves across a pulse-order boundary and resolve abrupt path changes between consecutive interferograms. By integrating these capabilities, we establish a powerful platform for high-speed, long-range metrology applications.

## 2. Methods

### 2.1. Basic concept

In this approach, a time-division-multiplexed electro-optic comb acts as a second-order Vernier caliper (**Figure 1**), simultaneously achieving a large NAR and a fast refresh rate. Specifically, the comb switches among three repetition-frequency states ($f_{\mathrm{r,1}}$, $f_{\mathrm{r,2}}$ and $f_{\mathrm{r,3}}$) in a repeating 1-2-3-2 sequence. Delaying the sampling branch by one slot brings adjacent states into overlap. The four configurations form Pair A (1|2 and 2|1) and Pair B (3|2 and 2|3). Here, $i|j$ denotes ranging with Comb $i$ in the direct branch and sampling with Comb $j$ in the delayed branch. The time difference between the measurement and reference interferogram peaks is converted to a residual optical delay $u_{\mathrm{i|j}}/f_{\mathrm{r,i}}$ in each configuration. Here, $u_{\mathrm{i|j}}$ is the fraction of one ranging pulse period represented by this delay. The pulse orders $N_{\mathrm{i|j}}$ are $n+n_{\mathrm{A}}$, $n$, $n+n_{\mathrm{B}}$, and $n$. The four fractions $u_{\mathrm{i|j}}$ jointly determine these orders. The propagation delay $\tau$ between the two arms then gives the target distance

$$L=\frac{c\tau}{n_g}=c\frac{N_{i|j}+u_{i|j}}{n_g f_{r,i}} \tag{1}$$

Here, $c$ is the speed of light in vacuum and $n_{\mathrm{g}}$ is the group refractive index. Within each pair, the combs exchange ranging and sampling roles. The first-order Vernier periods for Pairs A and B are $1/\Delta f_{\mathrm{r,A}}$ and $1/\Delta f_{\mathrm{r,B}}$, where $\Delta f_{\mathrm{r,A}}=\left|f_{\mathrm{r,1}}-f_{\mathrm{r,2}}\right|$ and $\Delta f_{\mathrm{r,B}}=\left|f_{\mathrm{r,3}}-f_{\mathrm{r,2}}\right|$. The NAR is ultimately set by the difference between the two first-order repetition-frequency differences, $\delta f_{\mathrm{r}}=\left|\Delta f_{\mathrm{r,A}}-\Delta f_{\mathrm{r,B}}\right|$. The corresponding second-order Vernier period is $1/\delta f_{\mathrm{r}}$, giving the NAR of

$$L_{NAR}=\frac{c}{n_g \delta f_r} \tag{2}$$

Crucially, this scheme decouples range extension from measurement speed: the NAR is determined by the small second-order difference, while the refresh rate remains at the fast first-order differences.

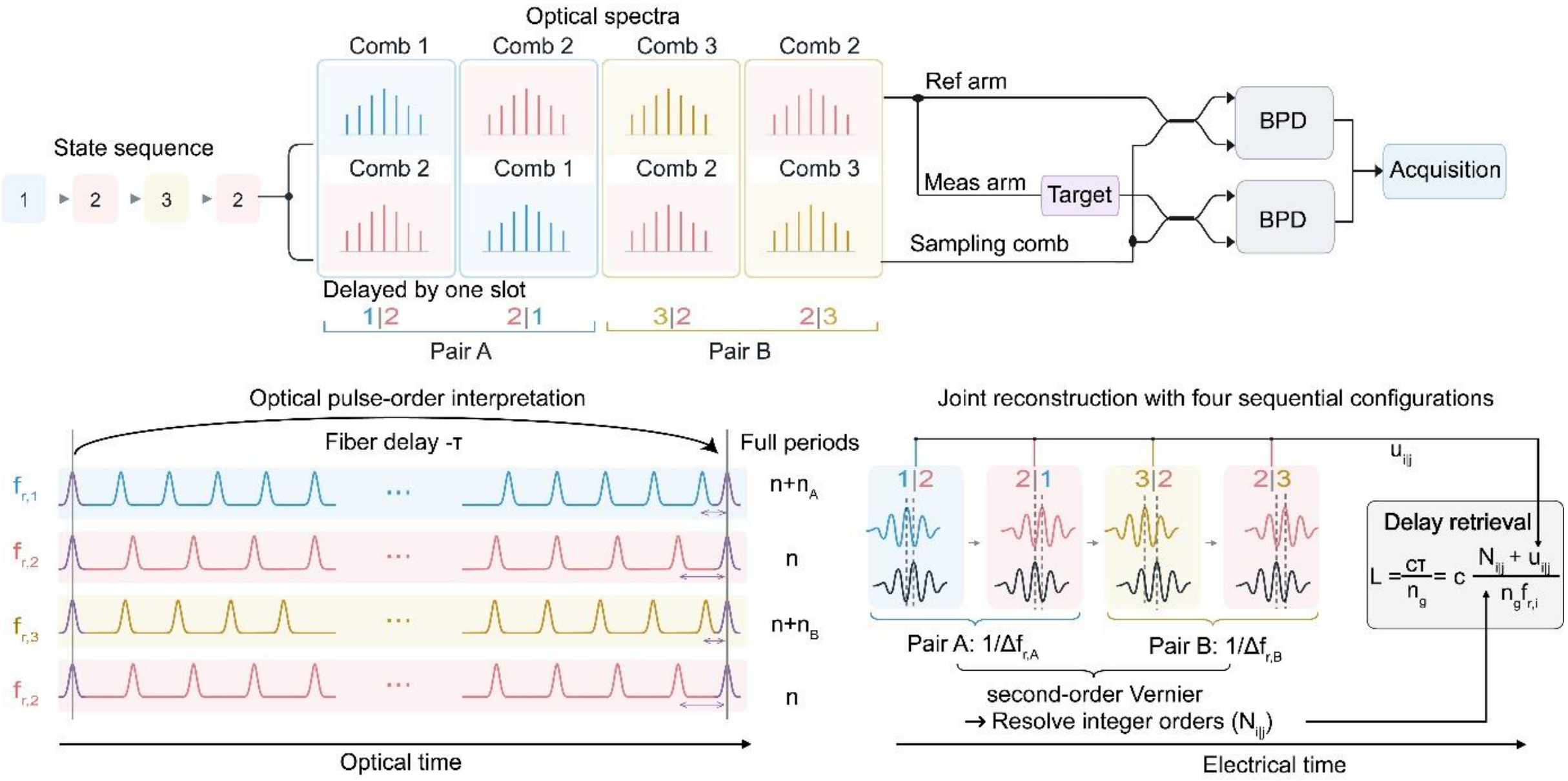

**Figure 1. Working principle.** Schematic of time-division-multiplexed ranging using a three-state repetition-frequency sequence (1-2-3-2). A one-slot delay in the sampling branch produces four configurations, grouped into Pair A (1|2, 2|1) and Pair B (3|2, 2|3). The corresponding pulse orders are $n+n_A$, $n$, $n+n_B$, and $n$, respectively. The four fractions $u_{i|j}$ jointly determine the pulse orders. Each configuration then yields the absolute distance. Abbreviations: Ref, reference; Meas, measurement; BPD, balanced photodetector.

## 2.2. Experimental setup

The experimental setup (**Figure 2a**) begins with a continuous-wave (CW) laser (NKT Photonics) modulated by a 40 GHz bandwidth intensity modulator (Keyang Photonics). This modulator is driven by electronic pulses from a picosecond pulse generator (PPG) fed by a signal generator (SG, ROHDE & SCHWARZ SMB 100A). An arbitrary waveform generator (AWG, SIGLENT SDG2122X) applies a periodic three-level voltage (**Figure 2b**, top) to frequency-modulate the SG. Consequently, the modulator produces optical pulses, forming a time-division-multiplexed electro-optic (EO) comb whose repetition frequency ($f_r$) switches around 5 GHz every 50 μs in a 200 μs cycle (**Figure 2b**, middle) [28,29]. The comb output is then split into a direct branch shifted by a 200 MHz acousto-optic modulator (AOM) to avoid frequency aliasing, and a delayed branch passing through a 10 km fiber to introduce a 50 μs slot delay (**Figure 2b**, bottom) [30]. As evidenced in **Figure 2c**, beating between overlapping comb states yields interferograms whose fast Fourier transform (FFT) exhibits an RF comb spacing of $\Delta f_r \approx 32$ MHz. Specifically, the two first-order repetition-frequency differences are set to $\Delta f_{r,A}=31.984$ MHz and $\Delta f_{r,B}=31.847$ MHz, yielding a second-order difference of $\delta f_r=137$ kHz. This extends the ideal NAR to 2.19 km in group optical path.

This architecture offers two practical advantages. First, extending from two-state to three-state operation requires no additional lasers, modulators, or RF sources, only reprogramming the AWG waveform. Second, pairing the 1-2-3-2 sequence with a 50 μs delay utilizes every time slot over a shared optical path, preventing hardware mismatch across states.

For ranging, the direct branch is divided into measurement (Meas) and reference (Ref) arms, which beat separately with the delayed sampling comb at two balanced photodetectors. **Figure 2d** shows the simultaneously recorded measurement and reference interferograms across all four sequential configurations (1|2, 2|1, 3|2 and 2|3) over 200 μs. The balanced architecture suppresses common-mode intensity noise within each channel.

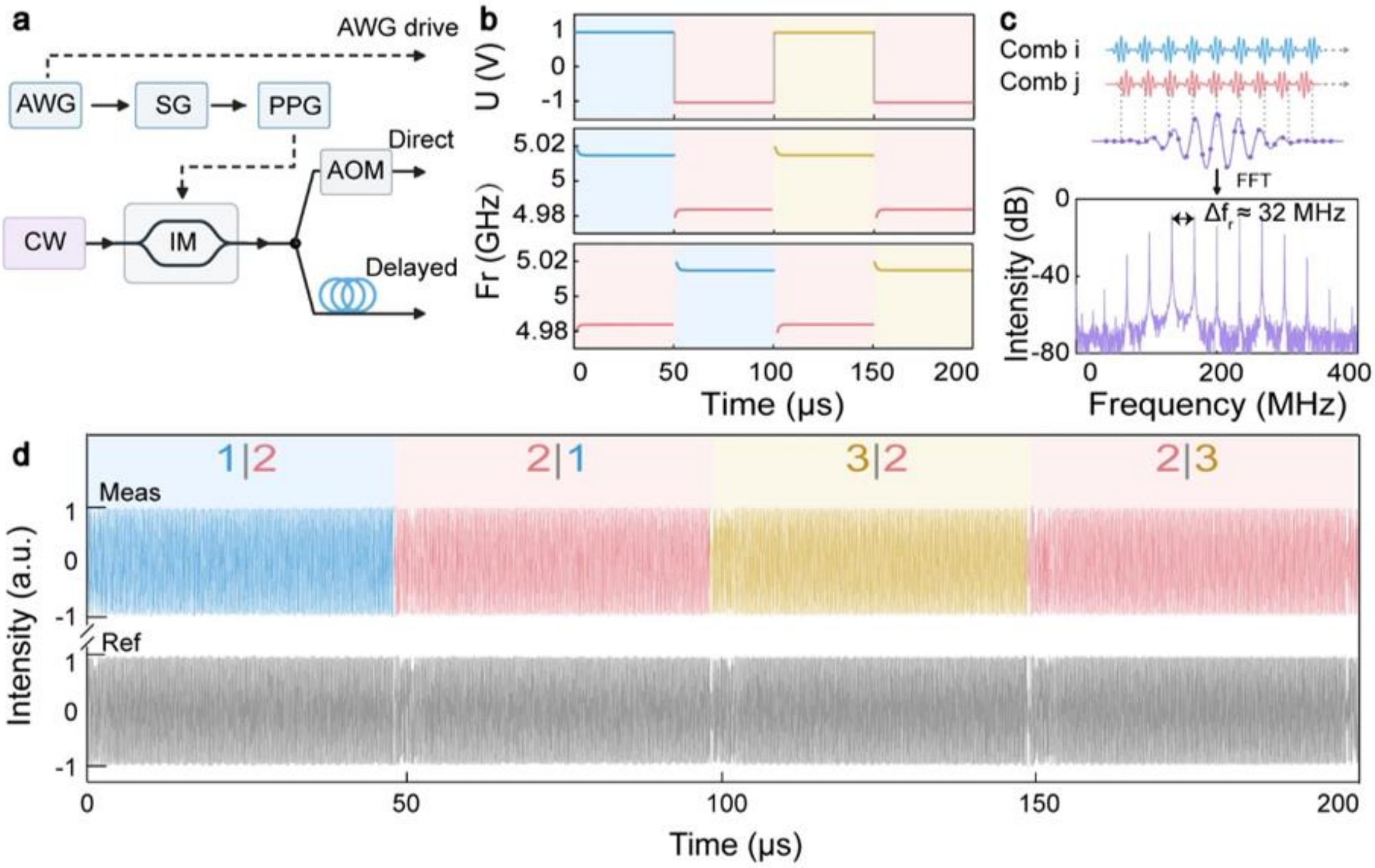

**Figure 2.** Experimental setup and characterization. a, Schematic of the time-division-multiplexed electro-optic comb generator. CW, continuous-wave laser; IM, intensity modulator; AWG, arbitrary waveform generator; SG, signal generator; PPG, picosecond pulse generator; AOM, acousto-optic modulator. b, AWG drive voltage (top) and corresponding repetition frequencies ($f_r$) of the direct (middle) and delayed (bottom) branches. c, Schematic of dual-comb beating between Comb $i$ and Comb $j$ and the resulting RF spectrum obtained via

fast Fourier transform (FFT), showing a repetition-frequency difference of $\Delta f_{\mathrm{r}} \approx 32$ MHz. d, Simultaneously recorded time-domain interferograms of the measurement (Meas) and reference (Ref) arms across the four configurations.

# 3. Results

## 3.1. Absolute ranging reconstruction

We first validate our ranging method under static conditions, where absolute distance reconstruction begins with the measurement and reference interferograms. Subtracting the peak positions of the two interferograms yields the electrical time differences ($\Delta t_{\mathrm{i|j}}$) across all four configurations (**Figure 3a**). These timing intervals are then processed to resolve the integer pulse orders (Supplementary Note 1). As shown in **Figure 3b**, all unrounded pulse-order differences ($\tilde{n}_{\mathrm{A}}$) fall within [3.5, 4.5] and are rounded to $n_{\mathrm{A}}=4$.

With resolved integer orders, each single-shot fractional delay directly yields the absolute distance. The reconstructed distance (**Figure 3c**) has a mean value of $\bar{L}=20.17071$ m. The corresponding residuals ($\Delta L=L-\bar{L}$) follow a Gaussian distribution with a standard deviation of $\sigma=49.5$ μm. A magnified view of the dashed region (**Figure 3d**) resolves individual single-shot measurements separated by 31.26 ns.

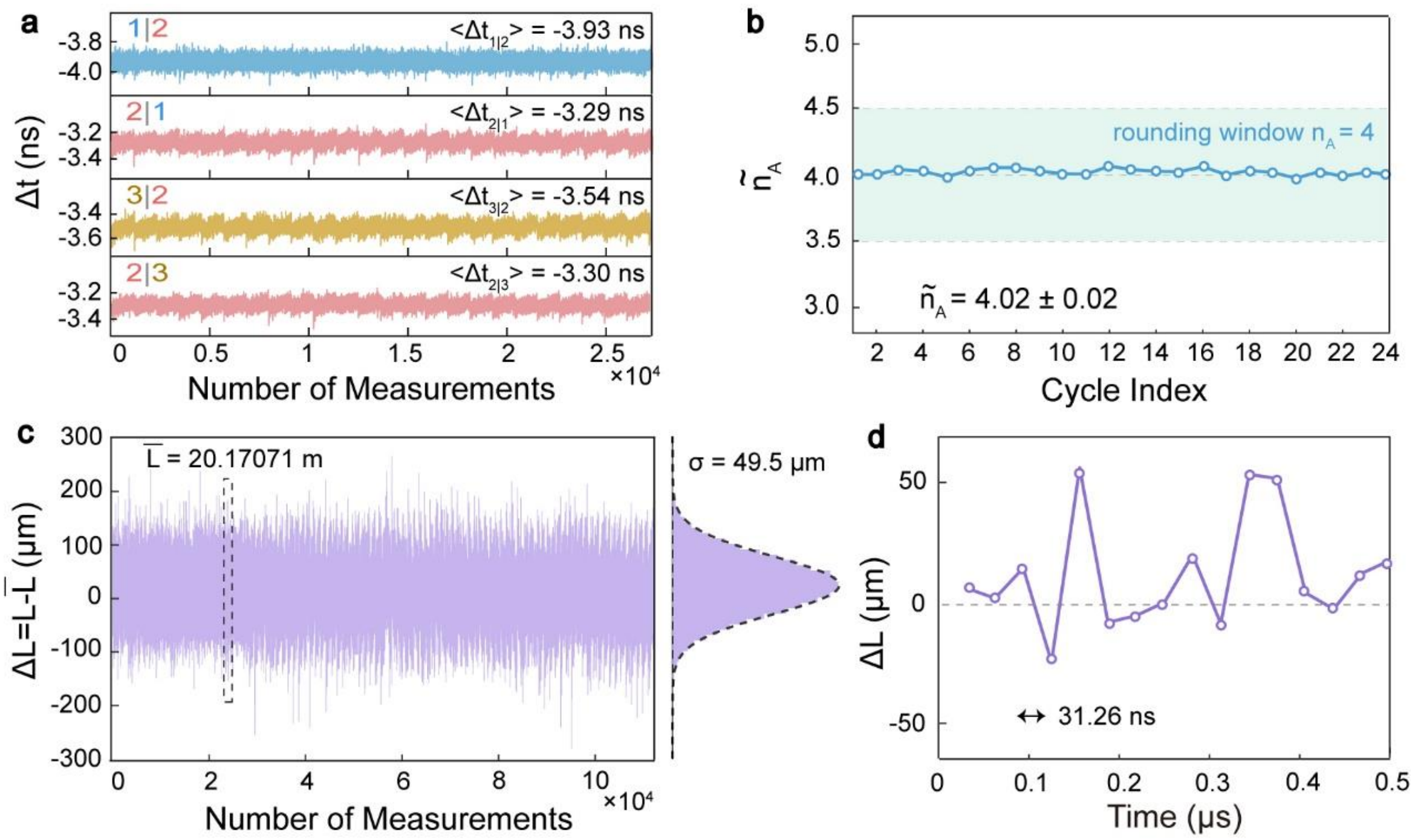

**Figure 3. Absolute distance measurement. a,** Electrical time differences ($\Delta t_{\mathrm{i|j}}$) between the measurement and reference interferogram peaks across the four sequential configurations, with mean values of −3.93, −3.29, −3.54, and −3.30 ns, respectively. **b,** Unrounded pulse-order

difference $\tilde{n}_A$ across 24 consecutive measurement cycles ($\tilde{n}_A$=4.02±0.02). **c,** Distance residuals ($\Delta L=L-\bar{L}$, left) around a mean distance of $\bar{L}$=20.17071 m, together with the residual histogram and Gaussian fit (right) yielding a standard deviation of $\sigma$=49.5 μm. **d,** Enlarged view of the dashed region in Figure 3c, showing consecutive single-shot measurements separated by 31.26 ns.

## 3.2. Long-distance timing correction and ranging stability

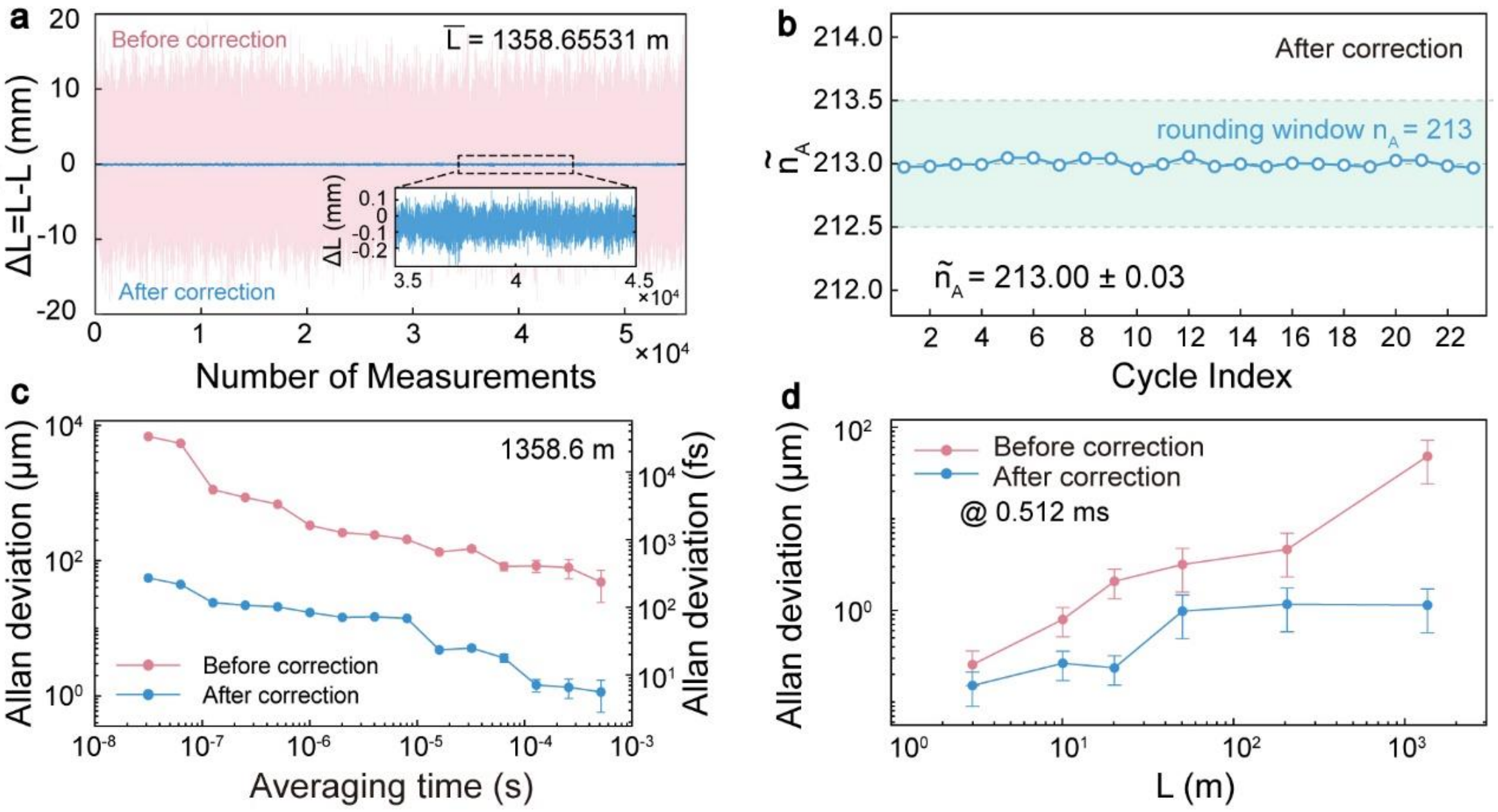

**Figure 2. Long-distance measurement and reference-assisted correction.** a, Single-shot distance residuals ($\Delta L=L-\bar{L}$) for a 1358.6 m fiber before (pink) and after (blue) reference-assisted correction; the inset shows a magnified view of the corrected residuals. b, Unrounded pulse-order difference ($\tilde{n}_A$) after correction over 23 consecutive cycles. c, Allan deviation versus averaging time at 1358.6 m before and after correction, expressed in distance (left axis) and delay (right axis). d, Allan deviation at 0.512 ms averaging time as a function of fiber length before and after correction.

To evaluate the long-distance measurement capability of our system, we employ a 1358.6 m fiber. Over such kilometer-scale distances, propagation delay and repetition-frequency settling create a mismatch between the measurement and reference pulses. This broadens the raw distance residuals to the millimeter level (pink curve, **Figure 4a**). By applying a reference-assisted correction to compensate for this delay-induced mismatch (Supplementary Note 2), the residuals are suppressed to the sub-millimeter level (blue curve and inset, **Figure 4a**). After correction, all unrounded pulse-order differences ($\tilde{n}_A$) fall within [212.5, 213.5] and are rounded to $n_A$=213 (**Figure 4b**). The correction reduces the Allan deviation by approximately two orders of magnitude. After correction, the Allan deviation drops to 55 μm at 31.26 ns and reaches 1.14 μm (5.6 fs) at 0.512 ms (**Figure 4c**), corresponding to a relative Allan deviation ($ADEV/\bar{L}$) of $8.4 \times 10^{-10}$. As evidenced in **Figure 4d**, the uncorrected Allan deviation at 0.512 ms increases markedly with fiber length owing to the longer propagation delay, whereas the corrected values remain around 1 μm across the entire measured range up to 1358.6 m. These results demonstrate the potential of the method for remote distance measurement [22] and for calibration of long-haul fiber networks for time-frequency transfer applications [31-33].

### 3.3. Dynamic absolute ranging

Beyond static long-range measurements, our method also enables seamless absolute tracking of moving targets, even across pulse-order boundaries or after signal loss. This dynamic capability is demonstrated by scanning a motorized delay line (**Figure 5a**). During the scan, the relative peak timings of the four configurations wrap sequentially (**Figure 5b**). Accordingly, $n_A$ and $n_B$ step from 2 to 1 and back to 2, while $n$ increases from 269 to 270 (**Figure 5c**). This 46 mm displacement exceeds the 41 mm pulse spacing in fiber without discontinuity at the boundary (**Figure 5c**). Integer-order resolution within a single 200 μs four-configuration cycle enables direct absolute recovery during intermittent acquisitions, demonstrating resilience of the method to signal interruptions.

High-refresh-rate dynamic ranging is further verified using an optical switch (**Figure 5d**). Two intensity modulators (IM1 and IM2), driven by complementary 1 MHz square waves, alternate between Path 1 and Path 2 every 0.5 μs. **Figure 5e** quantifies the deviations of the switched measurements from each arm’s single-path baseline. The magnified view (**Figure 5f**) resolves the 19.2 mm step between adjacent samples, highlighting the system’s capability for real-time absolute ranging at the 32 MHz refresh rate.

We note that our time-division-multiplexed scheme constrains the measurable target velocity (determined by the 200 μs switching cycle), resulting in integer-order misassignment when tracking rapidly moving targets. Two potential solutions exist: 1) using a shorter delay fiber to reduce the time-slot duration, or 2) implementing a parallel multi-comb architecture to acquire all four configurations simultaneously, though this would increase system complexity.

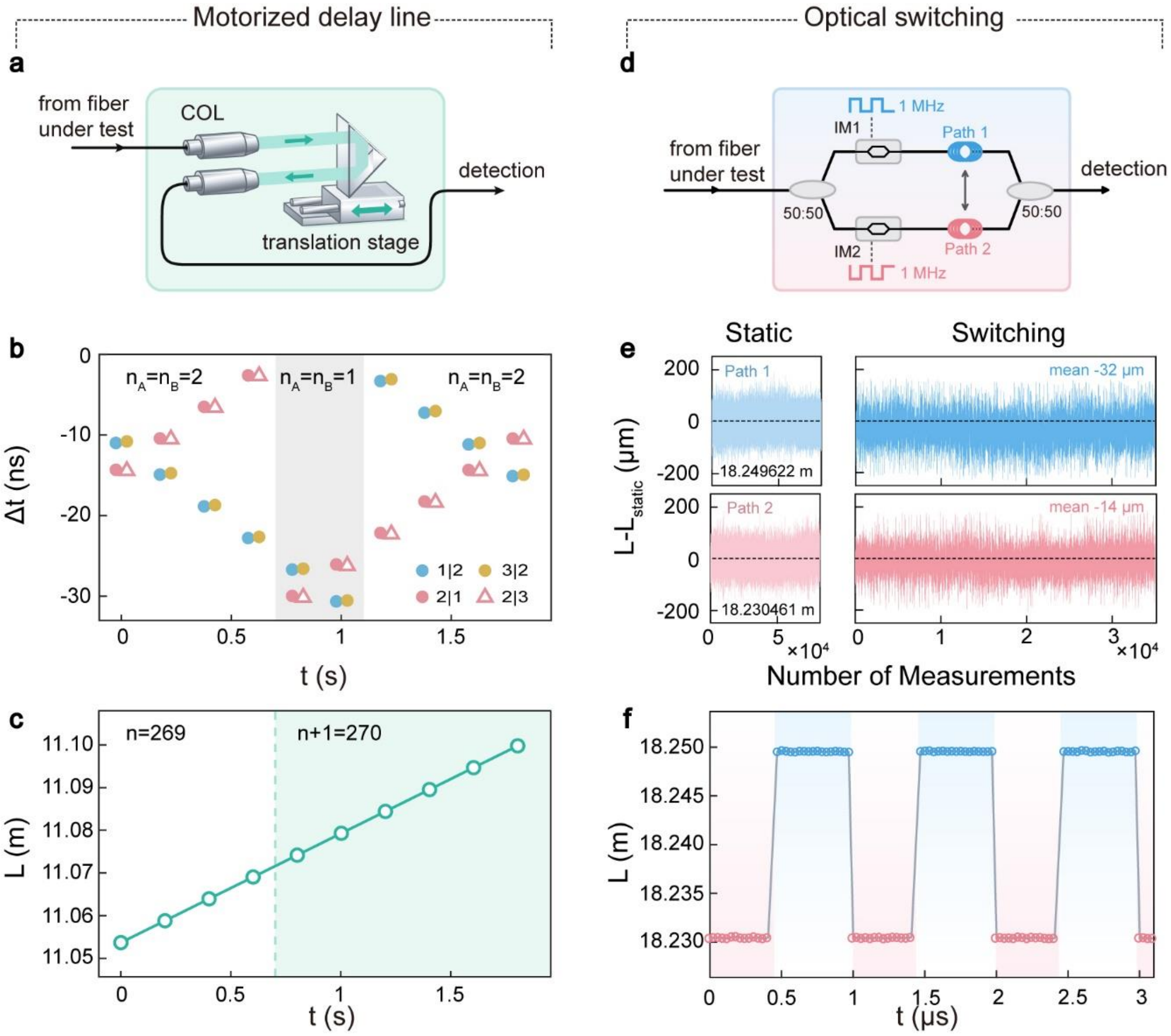

**Figure 3. Pulse-order boundary crossing and dynamic absolute ranging.** **a,** Motorized delay line placed after the fiber under test. COL, collimator. **b,** Segment-averaged relative peak timings of the four configurations during the scan; the shaded region marks the segments where $n_A$ and $n_B$ step from 2 to 1. **c,** Absolute distance reconstructed independently in each segment. **d,** Optical switch formed by two intensity modulators driven by complementary 1 MHz square waves. **e,** Deviations from the static mean of each path, measured with only one path connected (left) and during switching (right). Dashed lines mark the single-path means. **f,** Expanded switching record, with one distance sample per interferogram.

## 4. Discussion

Benefiting from the second-order Vernier scheme, our system decouples the NAR from the refresh rate by assigning them to two distinct frequency scales: the pairwise repetition-frequency differences set the refresh rate, whereas their second-order difference governs ambiguity resolution. In conventional repetition-frequency interchanging dual-comb ranging [34,35], both metrics are tied to the same $\Delta f_r$, constraining the extended group optical path to the single-pair Vernier limit of $c/\Delta f_r$. **Figure 6** compares the group optical path versus $\Delta f_r$ for reported dual-comb ranging systems [16,18,20-22,24,25,36,37], which generally lie below the $c/\Delta f_r$ dashed line. By contrast, our approach breaks this trade-off, achieving a kilometer-scale group optical path at high $\Delta f_r$ and surpassing the single-pair limit by more than two orders of magnitude. In addition, compared with microresonator [38-40] or mode-locked comb [41-43] architectures, our single-modulator, time-division-multiplexed EO comb offers reduced complexity and flexible electronic programmability, both crucial for practical use. Moreover, with all Vernier scales defined electronically by the AWG waveform, both the refresh rate and the NAR can be reconfigured on demand without modifying the optical hardware.

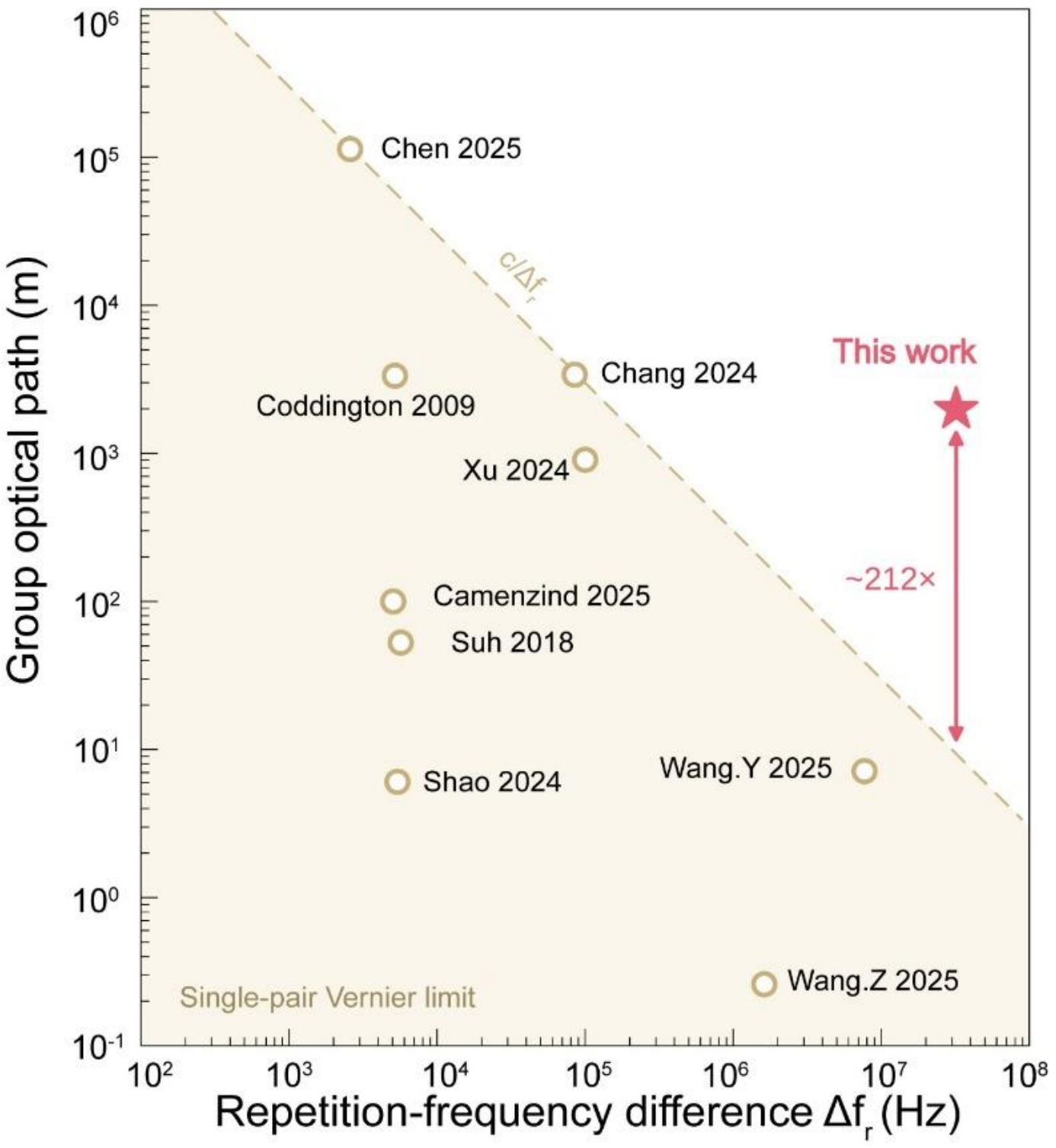

**Figure 6. Performance comparison of dual-comb ranging systems.** Maximum reported experimental group optical path length versus repetition-frequency difference ($\Delta f_r$) for selected dual-comb ranging systems. Distances are expressed as group optical path lengths, accounting for the propagation medium and single-pass or round-trip geometry. The dashed line indicates the single-pair Vernier limit ($c/\Delta f_r$). For this work, the measured 1358.6 m fiber corresponds to a group optical path of approximately 1.99 km, exceeding the single-pair limit by ~212×.

Despite these advantages, the current implementation remains constrained by repetition-frequency settling and finite optical spectral bandwidth. Although reference-assisted correction effectively suppresses the length-dependent settling error on long fibers, a faster-settling modulation path would remove this error directly at the source. Furthermore, the finite spectral bandwidth of the single-modulator EO comb limits the distance sensitivity. Broadening the comb spectrum (for instance, through cascaded phase modulators [44-47] or nonlinear spectral broadening with dispersion compensation [48,49]) would narrow the interferogram envelopes and enhance sensitivity. This improvement would also widen the noise margin for integer-order assignment, supporting smaller $\delta f_{\mathrm{r}}$ values or programmable higher-order Vernier sequences to extend the NAR even further.

These same factors also limit the ranging precision. Broad envelopes increase peak-finding errors, while fast frequency switching adds settling errors and RF timing jitter. However, this work focuses on a kilometer-scale NAR at a high refresh rate rather than maximum precision. With the same setup, precision can be improved by broadening the spectrum and using low-noise RF sources.

With its simple single-modulator architecture and electronically reconfigurable Vernier scales, this approach holds promise for applications demanding both high refresh rates and kilometer-scale absolute ranging, such as autonomous navigation, aerospace positioning, and large-scale mapping.

## 5. Conclusion

In conclusion, we introduce a second-order Vernier absolute ranging technique enabled by a time-division-multiplexed electro-optic comb. By combining four programmable configurations with dual-channel balanced detection, our system achieves a 32 MHz refresh rate and 1.14 μm (5.6 fs) precision over a 1358.6 m fiber. Our approach decouples the NAR from the refresh rate, extending the group optical path to 1.99 km (∼212× beyond the single-pair Vernier limit) without multi-laser complexity. With these features, our method is promising for high-speed LiDAR and remote sensing applications.

## Acknowledgements

This work is financially supported by Quantum Science and Technology-National Science and Technology Major Project (2023ZD0301000) and Fundamental and Interdisciplinary Disciplines Breakthrough Plan of the Ministry of Education of China (JYB2025XDXM112).

## Conflict of Interest

The authors declare no competing interests.

## Data Availability Statement

The data that support the findings of this study are available from the corresponding author upon reasonable request.